\documentclass[a4paper,11pt]{article}

\PassOptionsToPackage{natbib=true}{biblatex}
\usepackage{tcs}
\counterwithout{theorem}{section}
\makeatletter
\@for\@tmpenv:=proposition,lemma,corollary,fact,definition,example,conjecture\do{\expandafter\let\csname the\@tmpenv\endcsname\thetheorem}
\makeatother
\makeatletter
\newcommand{\fallbackcref}[1]{\expandafter\fallbackcref@dispatch#1:\@nil{#1}}
\def\fallbackcref@dispatch#1:#2\@nil#3{%
    \@ifundefined{fallbackcref@#1}{\ref{#3}}{\csname fallbackcref@#1\endcsname{#3}}%
}
\def\fallbackcref@thm#1{Theorem~\ref{#1}}
\def\fallbackcref@theorem#1{Theorem~\ref{#1}}
\def\fallbackcref@conj#1{Conjecture~\ref{#1}}
\def\fallbackcref@lemma#1{Lemma~\ref{#1}}
\def\fallbackcref@lem#1{Lemma~\ref{#1}}
\def\fallbackcref@prop#1{Proposition~\ref{#1}}
\def\fallbackcref@cor#1{Corollary~\ref{#1}}
\def\fallbackcref@def#1{Definition~\ref{#1}}
\def\fallbackcref@eq#1{Equation~\eqref{#1}}
\def\fallbackcref@sec#1{Section~\ref{#1}}
\newcommand{\installfallbackcref}{%
    \renewcommand{\cref}[1]{\fallbackcref{##1}}%
    \renewcommand{\Cref}[1]{\fallbackcref{##1}}%
}
\makeatother

\IfFileExists{cleveref.sty}{
    \crefname{theorem}{Theorem}{Theorems}
    \Crefname{theorem}{Theorem}{Theorems}
    \crefname{thm}{Theorem}{Theorems}
    \Crefname{thm}{Theorem}{Theorems}
    \crefname{conjecture}{Conjecture}{Conjectures}
    \Crefname{conjecture}{Conjecture}{Conjectures}
    \crefname{definition}{Definition}{Definitions}
    \Crefname{definition}{Definition}{Definitions}
    \crefname{lemma}{Lemma}{Lemmas}
    \Crefname{lemma}{Lemma}{Lemmas}
    \crefname{proposition}{Proposition}{Propositions}
    \Crefname{proposition}{Proposition}{Propositions}
    \crefname{corollary}{Corollary}{Corollaries}
    \Crefname{corollary}{Corollary}{Corollaries}
    \crefname{equation}{Equation}{Equations}
    \Crefname{equation}{Equation}{Equations}
}{
    \installfallbackcref
}

\newcommand{\khat}{\widehat{k}}
\usetikzlibrary{arrows.meta,positioning,calc,decorations.pathreplacing,shadows}
\usepackage{fontawesome5}
\usepackage{tabularx}
\usepackage{colortbl}
\usepackage{pgfplots}
\pgfplotsset{compat=1.18}
\colorlet{seller}{blue!60!black}
\colorlet{buyer}{orange!85!black}
\newcommand{\kstar}{k^\star}
\newcommand{\cO}{\mathcal{O}}

\begin{document}

\title{Trust and Verification in the New Data Economy}
\date{\today}
\author{%
\begin{tabular}[t]{@{}c@{}}Pablo D. Azar\\{\small Federal Reserve Bank of New York}\end{tabular}\hspace{.5em}%
\begin{tabular}[t]{@{}c@{}}Shafi Goldwasser\\{\small MIT}\end{tabular}\hspace{1.1em}%
\begin{tabular}[t]{@{}c@{}}Ankur Moitra\\{\small MIT}\end{tabular}\hspace{1.1em}%
\begin{tabular}[t]{@{}c@{}}Juan C.\ Perdomo\\{\small NYU}\end{tabular}%
}

\maketitle
\thispagestyle{empty}
{\renewcommand{\thefootnote}{}\footnotetext{The views in this paper are the authors' alone and do not represent the views of the Federal Reserve Bank of New York or the Federal Reserve System.}}

\begin{abstract}
The scale and economic incentives around data in the modern economy raise newfound issues of trust and safety. Increasingly so, the primary barrier to using data in scientific or commercial domains is not whether data can be processed efficiently, but rather if we can trust its underlying quality and authenticity. In this work, we draw on ideas from interactive proof systems to develop a cryptographic protocol whereby a Buyer can efficiently verify statements regarding the quality of a Seller's database while manually inspecting the minimum possible number of rows. We discuss a range of potential applications of this procedure across domains such as AI, carbon credit markets, and bureaucratic audits (to name a few), highlighting how it enables new forms of secure, incentive-aligned data contracts.
\end{abstract}

% \newpage
\setcounter{page}{1}

\begin{figure}[t]
\centering
% Figure 1: high-level picture. The Seller holds a dataset and makes a claim about it; the two parties
% exchange messages, and the Buyer inspects only a handful of rows (the audit sample) before deciding.
\begin{tikzpicture}[
  x=1cm, y=1cm, font=\small,
  party/.style={rectangle, rounded corners=4pt, draw=#1, fill=#1!15, line width=0.9pt, font=\small\bfseries, text=#1!60!black, minimum width=1.7cm, minimum height=7mm},
  bubble/.style={rectangle, rounded corners=3pt, draw=#1, fill=white, font=\scriptsize, inner sep=3pt, text=#1!60!black, align=center},
  msg/.style={-{Stealth[length=2mm]}, #1, line width=0.9pt},
  msglabel/.style={font=\scriptsize, text=#1!70!black, fill=white, inner sep=1.5pt},
  link/.style={#1!60, densely dashed, line width=0.7pt},
  note/.style={font=\scriptsize, text=black!60, align=center},
  card/.style={rectangle, rounded corners=4pt, draw=black!30, fill=white, inner sep=5pt, drop shadow={opacity=0.15}},
]
\colorlet{seller}{blue!60!black}
\colorlet{buyer}{orange!85!black}
\colorlet{inS}{green!60!black}

% ---------- the dataset: a short table of rows (top left) ----------
\def\rowh{0.19}
\def\roww{2.8}
\def\nrows{16}
\def\tx{-1.0}
\def\ty{1.5}
\foreach \i in {1,...,\nrows} {
  \pgfmathsetmacro{\y}{(\nrows/2 - \i + 0.5)*\rowh + \ty}
  \fill[black!8] (\tx-\roww/2, \y-\rowh/2+0.02) rectangle (\tx+\roww/2, \y+\rowh/2-0.02);
}
\foreach \i in {2,5,8,11,14} {
  \pgfmathsetmacro{\y}{(\nrows/2 - \i + 0.5)*\rowh + \ty}
  \fill[inS!35] (\tx-\roww/2, \y-\rowh/2+0.02) rectangle (\tx+\roww/2, \y+\rowh/2-0.02);
}
\foreach \x in {-0.95,-0.2,0.65} \draw[white, line width=0.8pt] (\tx+\x, \ty-\nrows*\rowh/2) -- (\tx+\x, \ty+\nrows*\rowh/2);
\draw[black!40, rounded corners=2pt] (\tx-\roww/2-0.06, \ty-\nrows*\rowh/2-0.06) rectangle (\tx+\roww/2+0.06, \ty+\nrows*\rowh/2+0.06);
\node[font=\small\bfseries, text=black!70] at (\tx, \ty+\nrows*\rowh/2+0.3) {Dataset $D$};
% inspected rows
\foreach \i/\j in {3/1, 9/2, 14/3} {
  \pgfmathsetmacro{\y}{(\nrows/2 - \i + 0.5)*\rowh + \ty}
  \draw[buyer, line width=1.1pt, rounded corners=1pt] (\tx-\roww/2-0.03, \y-\rowh/2) rectangle (\tx+\roww/2+0.03, \y+\rowh/2);
  \coordinate (insp\j) at (\tx+\roww/2+0.03, \y);
}

% ---------- the audit sample card (top right) ----------
\node[card, anchor=west] (cardbox) at (1.6, \ty) {%
  \begin{tikzpicture}[font=\scriptsize]
    \node[anchor=west, font=\scriptsize\bfseries, text=black!70] at (0,0) {Audit sample};
    \node[anchor=west, rectangle, rounded corners=3pt, fill=inS!25, text=inS!70!black, font=\scriptsize\bfseries, inner sep=2pt] at (1.95,0) {3/3};
    \foreach \j/\id in {1/08412, 2/31877, 3/77209} {
      \node[text=inS, anchor=west] at (0, -0.4*\j) {\faCheckCircle};
      \node[anchor=west, text=black!70] at (0.35, -0.4*\j) {row \#\id};
      \coordinate (entry\j) at (0, -0.4*\j);
    }
  \end{tikzpicture}};
\foreach \j in {1,2,3}
  \draw[buyer, densely dotted, line width=0.8pt] (insp\j) -- ($(cardbox.west)+(0,{0.55-0.4*\j})$);

% ---------- the parties (bottom), exchanging messages ----------
\node[party=seller] (seller) at (-6.0, -1.4) {Seller};
\node[text=seller!80, font=\Huge, above=1mm of seller] (sicon) {\faUserTie};
\node[text=seller!70, font=\LARGE, right=0.5mm of sicon, yshift=-2mm] {\faHandHoldingUsd};

\node[party=buyer] (buyer) at (6.0, -1.4) {Buyer};
\node[text=buyer!90, font=\Huge, above=1mm of buyer] (bicon) {\faUserCheck};
\node[text=yellow!60!orange, font=\large, right=0.5mm of bicon, yshift=-2mm] {\faCoins};

\draw[msg=seller] ($(seller.east)+(0,0.12)$) to[out=20, in=160, looseness=0.8] node[msglabel=seller, pos=0.5] {reveals rows and answers} ($(buyer.west)+(0,0.12)$);
\draw[msg=buyer]  ($(buyer.west)+(0,-0.12)$) to[out=-160, in=-20, looseness=0.8] node[msglabel=buyer, pos=0.5] {submits random challenges} ($(seller.east)+(0,-0.12)$);

% each party also points to the dataset
\draw[msg=seller, shorten >=3pt] (sicon.north east) to[bend left=12] ($(\tx-\roww/2-0.06, \ty)$);
\draw[msg=buyer, shorten >=3pt]  ($(bicon.north)+(0.15,0)$) to[bend right=12] (cardbox.east);
\end{tikzpicture}
\caption{The data audit problem. The Seller holds a large dataset $D$ and claims it satisfies a given property. By exchanging short messages with the Seller, the Buyer verifies the claim while manually inspecting only a handful of its elements.}
\label{fig:overview}
\end{figure}
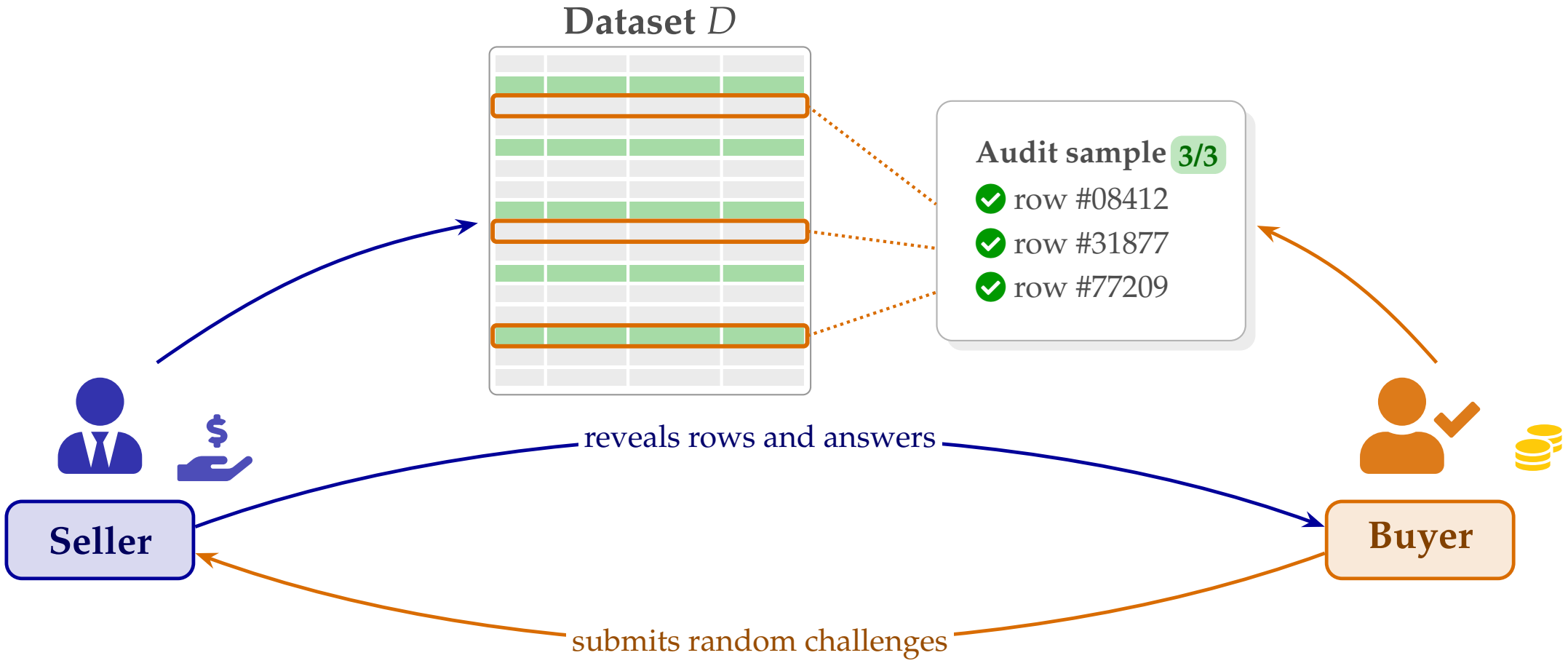

\section{Introduction}

As the datasets we use in scientific and commercial applications continue to grow in scale, rigorously verifying their authenticity and underlying quality has become a core challenge.
Consider, for example, the problem of analyzing a rare disease. Modern computing hardware and coding agents make it easier than ever before to fit statistical models to huge patient databases. Yet, the validity of any analysis is inevitably bottlenecked by the validity of the underlying data. And carefully understanding whether the data truly captures the disease patterns and patient population we aim to study is no easier than it was a decade ago. 

To rigorously check whether data is ``valid'' in the sense that each patient in the database was properly labeled with the rare disease, we cannot rely on computers alone. Rather, we need to hire one (or multiple) experts to manually inspect medical records. The time and money involved in this laborious auditing process make it unaffordable to carefully check every record in the patient database.

In practice, consumers often take it on faith that the vendor who sold or collected the data did not falsify or mislabel records. Unsurprisingly, this has led to several high-profile fraud cases. Fabricated COVID patient data collected by a private company forced researchers to retract studies from top medical journals~\cite{npr2020hydroxychloroquine}. In commercial contexts, startup founders and data labeling companies have defrauded investors and clients out of huge sums of money based on inflated, fabricated data~\cite{doj2025javice,blum2025scale}. Beyond trust, the other common alternative is for consumers to verify data themselves via spot checks. Random inspections have strong guarantees of statistical validity. Yet, to derive accurate inferences they require users to inspect subsets that are still too large to carefully audit.

Motivated by this need to develop more efficient and trustworthy mechanisms for data audits, in this work we introduce a protocol that leverages interactive proof systems and ideas from mechanism design to verify large datasets. Our method enables a Seller (that is, a prover) to convince a Buyer (i.e.\ verifier) of the value of a dataset while requiring the Buyer to manually inspect the minimum possible number of elements. In particular, the necessary number of inspections is significantly smaller than those necessary via random spot checks.

We discuss a range of possible applications of this protocol across government, science, and electronic commerce, illustrating how it can be used to guarantee trust in data transactions (see Section~\ref{sec:applications} and Figure~\ref{fig:applications}). We pay specific attention to its applications within AI, where the protocol can be used to efficiently verify the quality of data generated by language models or the actions taken by AI agents. We conclude with a broader discussion of future work aiming to develop rigorous foundations of trust and safety in the modern data ecosystem.

\section{The Data Audit Problem and Technical Preliminaries}
\label{sec:prelim}

We start by introducing the simplest version of the data audit problem we study in this paper. Later on, we will generalize the setup to consider more complex auditing tasks. 

Continuing the rare disease example from the introduction, we consider a setting where a Seller holds a dataset $D = \{1, \ldots, N\}$ consisting of $N$ elements where $N$ should be thought of as a large number. They wish to prove to a Buyer that $D$ contains a subset $S$ of size $k^\star$ where each element $x$ in the set $S$ satisfies a particular property. For example, $D$ might be the entire patient database and $S \subset D$ is all patients that have a particular rare disease. The Seller wants to convince the Buyer of the approximate count of these patients.

The Seller has access to the entire dataset $D$, and the Buyer has, to start, no knowledge of it at all. We only assume that when presented with any row (element) $x$ from the database, the Buyer can manually inspect whether or not the element $x$ is in $S$. That is, given access to any patient's records, they can verify whether that patient does or does not have the disease. See Figure~\ref{fig:overview} for a visual illustration.

At the start of the audit, the Seller announces to the Buyer that the size of $S$ is (purportedly) $\khat$. Given an accuracy parameter $\eps > 0$, the goal of the auditing mechanism is for the Buyer to check, in as efficient a manner as possible, whether the Seller's claim of  $\khat$ is within a multiplicative factor $\eps$ of the true value: 
\begin{align*}
(1-\eps) \kstar \leqslant \khat \leqslant (1+\eps) \kstar.
\end{align*}
For instance, if $\eps = .01$, the Buyer aims to understand the true number of patients in the database that have the rare disease up to a $1\%$ error while inspecting a minimum number of rows. 

Note that this multiplicative error guarantee is stronger than the typical \emph{additive} error guarantee studied in the literature (e.g. \cite{rothblum2013ipp}) where $|\khat - \kstar|\leq \eps \cdot N$ ($N$ is again the size of the database $D$). In particular, since $\kstar \le N$, the multiplicative error is never larger. Furthermore, it can be much tighter in settings like the rare disease example where $\kstar$ is much smaller than $N$.

As part of the protocol, the Buyer is allowed to employ randomness. We say that the protocol has completeness $\delta_c$ if, whenever the Seller is truthful and claims a value $\khat$ that lies in the right range $(1-\eps) \kstar \leqslant \khat \leqslant (1+\eps) \kstar$, the Buyer accepts the claim with probability at least $\delta_c$ over the underlying randomness. On the other hand, the protocol has soundness $\delta_s$ if the probability that the Buyer accepts a false claim where $\khat$ is not in $[(1-\eps) \kstar, (1+\eps) \kstar]$ is at most $\delta_s$. For intuition, set $\delta_c = 1$ and $\delta_s=10^{-5}$. The Buyer always accepts an honest claim and rejects a false claim $99.999\%$ of the time.

The overarching motivation is that the Buyer's valuation of the dataset is proportional to the value of $\kstar$. In this simple example, $\kstar$ is the number of rare disease patients. Later on, we will consider other, richer notions where $\kstar$ is a function of \emph{all} of the rows in the database and not just a particular subset. The crux of the problem is: How can we set up a verification mechanism where the Buyer can efficiently check that the Seller's claim is close to $\kstar$ and a payment rule where the Buyer is guaranteed to always receive their money's worth?

\section{The Limits of Random Inspections}\label{sec:random-audits}

A core part of our contribution is to highlight the role of incentives and interaction in data audits. To illustrate the value added by these ideas and the improvements conferred by our procedure, we start by reviewing what's possible if there is no interactivity and the Buyer works alone to verify the claim. 

In particular, consider the following simple and practically relevant auditing procedure alluded to in the introduction. Instead of engaging in an interactive protocol, the Buyer works to estimate $\khat \approx k^\star$ themselves by randomly inspecting elements in the database $D$ and computing the average fraction that lie in the subset $S$. More precisely, they perform the following procedure.

\begin{enumerate}
    \item Draw elements $x_1, \dots, x_n$ uniformly at random from $D$.
    \item Estimate $\khat$ by computing the average number of elements that belong to $S$ $$\khat = N \cdot \frac{1}{n} \sum_{i=1}^n 1\{x_i \in S\}.$$ 
\end{enumerate}
The estimate $\khat$ is unbiased and converges to the true value of $\kstar$ as $n$ goes to infinity since: $$\E[1\{x_i \in S\}] =\Pr[x \in S] = k^\star / N.$$

While simple to carry out, these random audits require the Buyer to manually inspect a number of samples that is impractically large. The following fact, which is by now folklore in the literature (see e.g. \cite{tsybakov2009introduction,yu1997assouad}), establishes a fundamental lower bound on the number of elements the Buyer must audit to derive valid inferences.

\begin{fact}
\label{fact:random-lb}
Let $\eps \leq .1$ and $\kstar \leq N/2$ with $\kstar \geq 100/\eps$. 
In order for the random spot check procedure to return an estimate $\khat$ such that $\Pr[(1-\eps)\kstar \leq \khat \leq (1+\eps)\kstar] \geq 1-\delta$ for every set $S \subseteq D$, it must be the case that
\begin{align*}
    n \;\geq\; \frac{1}{9} \cdot \frac{N}{k^\star} \cdot \frac{\log(1/(4\delta))}{\eps^2}.
\end{align*}
\end{fact}

That is, the Buyer must inspect a number of samples that scales inversely with the density of $S$ in $D$, $k^\star/N = |S| /|D|$, and the square of the accuracy parameter, $1/\eps^2$. 
For problems like the rare disease example, the size of $S$ (the number of patients with a rare disease) is small relative to the entire patient population. Multiplying this ratio by $1/\eps^2$, we get that the number of rows that the Buyer needs to sample is unaffordably large. 

For instance, if 1\% of the population has the rare disease, estimating $\kstar$ within $1\%$ error requires at least a million random inspections. Obviously, this only improves upon checking every element in the database if there are more than a million patients in total to begin with.

\section{Our Approximate Counting Protocol}
\label{sec:protocol}

In this section, we introduce our main result: a protocol in which, by paying the Seller for the work they do and repeatedly asking them easily verifiable challenges about the dataset, the Buyer can derive an $\eps$-accurate estimate $\khat$ with probability $1-\delta_s$ while manually inspecting at most 
$$\left \lceil\frac{\log(1/\delta_s)}{\log(1+\eps)} \right \rceil$$
elements of the database. In particular, the number of inspections does not depend on the size of $|S|=\kstar$ or the database $|D|=N$. Furthermore, since $1/\log(1+\eps)\approx 1/\eps$, the dependence on the accuracy parameter is quadratically better than in random sampling ($1/\eps$ vs. $1/\eps^2$). It is in fact information-theoretically optimal across all possible protocols as we will prove later on.

\begin{figure}[t]
\centering
% Figure: the approximate counting protocol. Input from main.tex inside a figure environment.
\begin{tikzpicture}[
  x=1cm, y=1cm,
  font=\small,
  cnt/.style={circle, draw=black!60, fill=white, minimum size=7.5mm, inner sep=0pt, font=\small\bfseries},
  oncnt/.style={cnt, draw=buyer, line width=1.1pt},
  leafin/.style={rectangle, rounded corners=1.5pt, draw=inS!70!black, fill=inS!35, minimum size=6mm, inner sep=0pt},
  leafout/.style={rectangle, rounded corners=1.5pt, draw=black!40, fill=black!8, minimum size=6mm, inner sep=0pt},
  edge/.style={draw=black!45, line width=0.6pt},
  onedge/.style={draw=buyer, line width=1.8pt},
  prob/.style={font=\scriptsize, text=buyer!80!black, fill=white, inner sep=1pt},
  step/.style={rectangle, rounded corners=3pt, draw=#1, fill=#1!10, line width=0.8pt, text width=4.4cm, minimum height=2.6cm, align=left, inner sep=5pt, font=\footnotesize, anchor=north},
  stepno/.style={circle, fill=#1, text=white, font=\scriptsize\bfseries, minimum size=4.5mm, inner sep=0pt},
  person/.style={rectangle, rounded corners=4pt, draw=#1, fill=#1!15, line width=0.9pt, font=\small\bfseries, text=#1!60!black, minimum width=1.6cm, minimum height=7mm},
  bubble/.style={rectangle, rounded corners=3pt, draw=#1, fill=white, font=\scriptsize, inner sep=3pt, text=#1!60!black},
]
\colorlet{seller}{blue!60!black}
\colorlet{buyer}{orange!85!black}
\colorlet{inS}{green!60!black}
\colorlet{rep}{black!70}

% ---------- three steps across the top ----------
\node[step=seller] (s1) at (-4.9,6.4) {\textbf{Payment rule.} The Buyer promises to pay the Seller proportional to the size of their claim $\khat$.};
\node[step=buyer] (s2) at (0,6.4) {\textbf{Tree inspection.} The Buyer checks the Seller's claim by randomly indexing into the database using a binary tree based on the Seller's claims.};
\node[step=rep] (s3) at (4.9,6.4) {\textbf{Repetition.} The inspection repeats $\lceil \log(1/\delta_s)/\log(1+\eps)\rceil$ times. The Buyer accepts the Seller's claim if and only if every inspection passes.};
\node[stepno=seller] at (s1.north west) {1};
\node[stepno=buyer] at (s2.north west) {2};
\node[stepno=rep] at (s3.north west) {3};

% ---------- the tree ----------
% depth 3, 8 leaves; counts c_v claimed by the Seller
\node[oncnt] (r)   at (0,2.4)      {4};
\node[oncnt] (a)   at (-2.4,1.2)   {3};
\node[cnt]   (b)   at ( 2.4,1.2)   {1};
\node[oncnt] (aa)  at (-3.6,0.0)   {2};
\node[cnt]   (ab)  at (-1.2,0.0)   {1};
\node[cnt]   (ba)  at ( 1.2,0.0)   {1};
\node[cnt]   (bb)  at ( 3.6,0.0)   {0};
\foreach \i/\x/\sty in {1/-4.2/leafin, 2/-3.0/leafin, 3/-1.8/leafout, 4/-0.6/leafin, 5/0.6/leafout, 6/1.8/leafin, 7/3.0/leafout, 8/4.2/leafout}
  \node[\sty] (l\i) at (\x,-1.3) {};
\foreach \i/\x in {1/-4.2, 2/-3.0, 3/-1.8, 4/-0.6, 5/0.6, 6/1.8, 7/3.0, 8/4.2}
  \node[font=\scriptsize, text=black!60] at (\x,-1.85) {$x_{\i}$};

\draw[edge] (r)--(b) (a)--(ab) (b)--(ba) (b)--(bb)
            (aa)--(l2) (ab)--(l3) (ab)--(l4) (ba)--(l5) (ba)--(l6) (bb)--(l7) (bb)--(l8);
\draw[onedge] (r)--(a) (a)--(aa) (aa)--(l1);
\node[prob] at (-1.35,1.95) {$\tfrac{3}{4}$};
\node[prob] at (-3.15,0.75) {$\tfrac{2}{3}$};
\node[prob] at (-4.05,-0.6) {$\tfrac{1}{2}$};
\node[prob, text=black!50] at ( 1.35,1.95) {$\tfrac{1}{4}$};
\node[prob, text=black!50] at (-1.65,0.75) {$\tfrac{1}{3}$};

% inspected leaf
\draw[buyer, line width=1.1pt] (l1.north west) rectangle (l1.south east);
\node[font=\scriptsize, text=buyer!80!black, align=center] at (-4.2,-2.5) {inspected:\\ $x_1\in S$ \checkmark};

% legend
\node[leafin, minimum size=4mm] (lg1) at (1.9,-2.55) {};
\node[anchor=west, font=\scriptsize] at (lg1.east) {element in $S$};
\node[leafout, minimum size=4mm] (lg2) at (4.6,-2.55) {};
\node[anchor=west, font=\scriptsize] at (lg2.east) {not in $S$};

% ---------- the two parties ----------
\node[person=seller] (seller) at (-5.6,2.4) {Seller};
\node[bubble=seller, anchor=north, align=center, text width=2.4cm] at ($(seller.south)+(0,-0.15)$) {Builds the tree and reveals the internal node counts.};
\node[person=buyer] (buyer) at (5.6,2.4) {Buyer};
\node[bubble=buyer, anchor=north, align=center, text width=2.4cm] at ($(buyer.south)+(0,-0.15)$) {Selects path to audit and checks consistency of Seller's claims.};
\end{tikzpicture}
\caption{The approximate counting protocol. The Seller constructs a binary tree where the leaf nodes correspond to elements in the database and the internal nodes are labeled with a claimed count $\khat_v$ of elements of $S$ below it. The Buyer picks a random path down the tree based on the claimed counts. When they reach a leaf node, the Buyer asks the Seller for that row of the database and manually checks whether it does or does not belong to the set. The inspection is repeated, and the Seller is paid only if every inspection passes.}
\label{fig:protocol}
\end{figure}
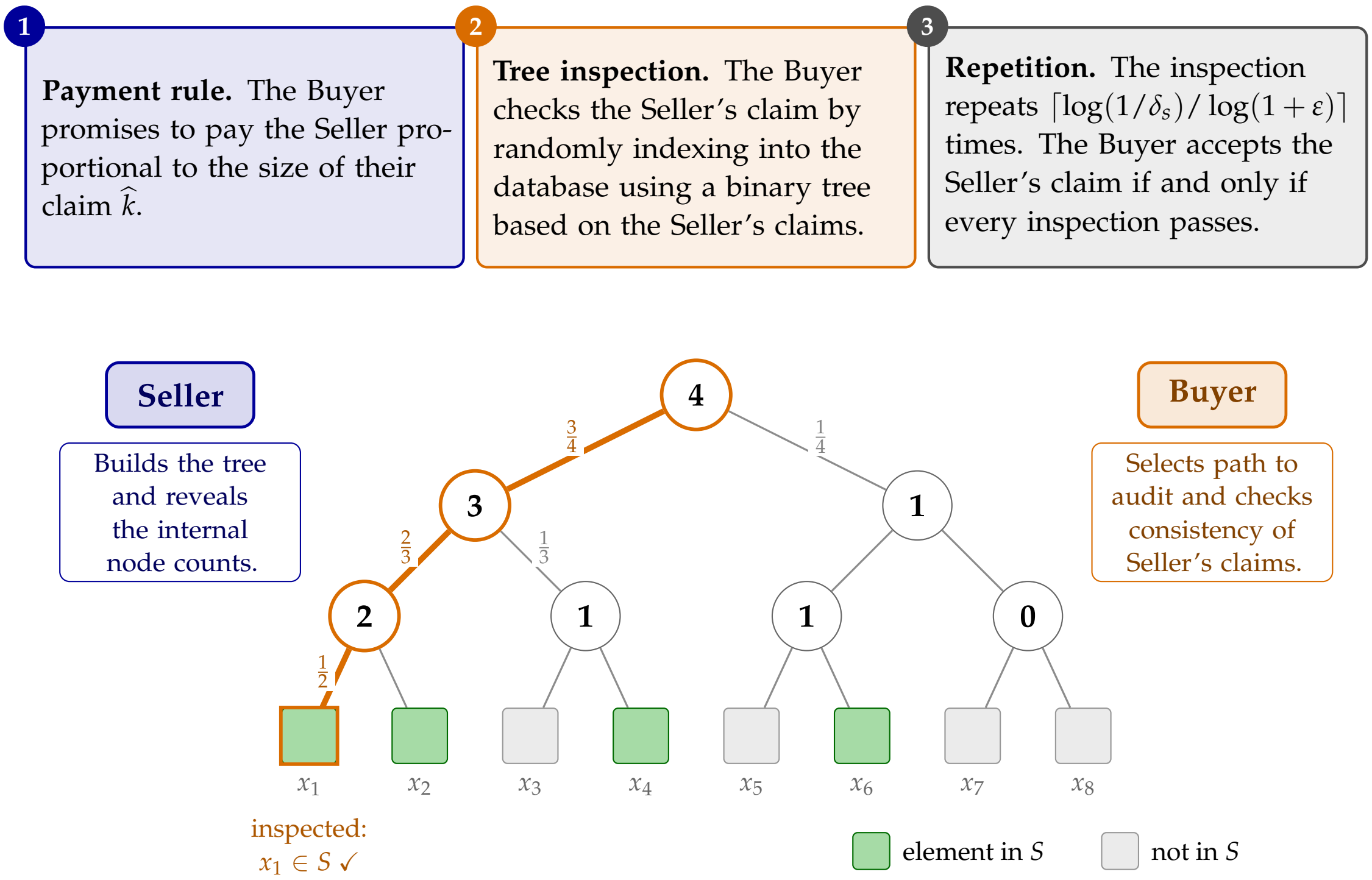

\paragraph{A Rational Seller.} We model the Seller as a rational agent that aims to maximize their utility from the transaction. In particular, they derive utility 
\begin{align}
\label{eq:seller_utility}
    U(\khat) = P(\khat) - C(\khat)
\end{align}
where $P(\khat)$ is the payment they receive and $C(\khat)$ is the cost they incur as part of the protocol. Crucially, the work the Seller performs depends on the size of the database $N$, the accuracy parameter $\eps$, as well as the soundness parameter $\delta_s$, but is by construction \emph{independent} of $\khat$. Since $\eps, N,$ and $\delta_s$ are fixed in advance, we set $C(\khat) = \alpha$ for some constant $\alpha >0$.

\paragraph{The Protocol.} At a high level, the protocol has 3 main components: a payment rule $P(\khat)$, an inspection step, and a repetition step. 

\begin{enumerate}
    \item \emph{Payment Rule.} As per the rationality model, the Seller looks to maximize their expected utility from the sale. The Buyer agrees to pay the Seller according to the rule, $$P(\khat) = 2 + \log(\khat) + \alpha,$$ if the Seller convinces them that the size of $S$ is approximately $\khat$ and 0 otherwise. Payment scales with $\khat$ to incentivize the Seller to convince the Buyer of as large a claim as possible. Furthermore, the Buyer's valuation of the data scales with the true value of $\kstar$.

     \item \emph{Inspection Step.} While incentives guarantee that a rational Seller will not underclaim $\khat$, interaction ensures that the Seller cannot overclaim $\khat$. Protection against overclaims means that the Buyer is ``always guaranteed their money's worth'' and never overpays for the data. In particular, both parties engage in the following protocol.
     
     Given the database $D$ of size $N$, the Seller first constructs a binary tree of depth $\lceil \log N \rceil$ where each leaf represents an element $x \in D$. Each internal node $v$ in the tree has a number $\khat_v \geq 0$ associated with it. Each $\khat_v$ is the claimed count of all of the leaf nodes for the subtree rooted at $v$ that belong to the set $S$. See \cref{fig:protocol} for a visual illustration.
     
     The inspection consists of both parties recursively traversing down the tree. At an internal node $v$, the Seller informs the Buyer of the count $\khat_v$ for that node as well as the values $\khat_L$ and $\khat_R$ for the left and right child of the node $v$. The Buyer checks that the counts are internally consistent $\khat_L+ \khat_R =\khat_v$. Then, they select the next node to visit proportional to its \emph{claimed} weight. That is, they pick the right child with probability $\khat_R / (\khat_R + \khat_L)$ and the left child with probability $\khat_L / (\khat_R + \khat_L)$. The process continues for $\lceil  \log N \rceil$ steps until they arrive at a leaf node at which point the inspection passes if and only if the label of the node is correct. That is, if $\khat_v = 1$ and the element $x$ is in the set $S$ or if $\khat_v=0$ and the element $x$ is not in the set. 

     \item \emph{Repetition.} The inspection step repeats $\lceil \log(1/\delta_s) / \log(1 + \eps) \rceil $ many times where in each inspection they pick a new random path down the tree as detailed above. The Buyer accepts the Seller's claim if and only if all of the inspections pass.
\end{enumerate}

The following theorem establishes the correctness of the protocol. We prove it for a more general version of the problem where each element of the database has a weight $w(x) \geq 0$ associated with it and $\kstar = \sum_{x \in D} w(x)$. Here, the value of dataset $D$ depends on \emph{all} of its elements. The set size version discussed up until this point is the special case where the weights $w(x) = 1\{x \in S\}$ are binary and indicate membership in $S$.

\begin{theorem}[Correctness]
\label{theorem:correctness}
The following statements are true regarding the protocol described above.
\begin{itemize}
    \item (Perfect Completeness). If the Seller is honest and reports $\khat=\kstar$ as well as all of the internal counts $\khat_v$ truthfully, then the Buyer accepts with probability 1. 
    \item (Rationality). Truthfully reporting $\khat = \kstar$ maximizes a rational Seller's expected utility.
    \item (Soundness). If the Seller presents an inflated claim $\khat \geq (1+\eps)\kstar$, then regardless of the Seller's reports, the probability the Buyer accepts the claim is at most $\delta_s$.
\end{itemize}
\end{theorem}

In short, the theorem establishes two high-level claims. First of all, it unconditionally guarantees that no matter whether the Seller is rational or not, the Buyer will essentially never accept an overclaim $\khat \geq (1+\eps)\kstar$. Therefore, \emph{ex-post} the Buyer can always be confident that they never overpaid for the dataset. They pay proportional to  $\khat$ and are secure in their belief that $\kstar \geq \khat / (1+\eps)$ regardless of the claims made by the Seller. We stress that this soundness guarantee holds against \emph{any} strategy employed by the Seller, however complicated it may be. If they overstate their claim $\khat$, no subsequent sequence of answers will convince the Buyer to accept their claim with probability more than $\delta_s$.
Conceptually, this safety against inflated estimates comes from the \emph{interactivity} of the protocol.

If one is further willing to assume that the Seller is rational, a condition that \emph{cannot} be unconditionally verified ex-post, then the Buyer is also convinced that the claim was not underreported and that $\khat \geq \kstar$. This bound comes from the \emph{incentive} aspect of the protocol.

As we discuss later on in the related work section, the combination of interactivity and incentives is the key contribution of our work which enables our core result: a tight two-sided estimate that $\kstar \leq \khat \leq (1+\eps)\kstar$. Before discussing how our work builds on and contributes to the broader literature, we summarize the computational properties of the protocol.

\begin{theorem}[Complexity]
The following statements are true regarding the protocol described above.
\begin{itemize}
    \item (Query Complexity). The Buyer manually inspects at most $\left \lceil \frac{\log(1/\delta_s)}{\log(1+\eps)}  \right\rceil$ elements of the database.
    \item (Round and Communication Complexity). The Buyer and Seller exchange $\mathcal{O}(\log(N)\log(1/\delta_s)/\eps)$ messages over that many rounds. Each message can be represented with $\mathcal{O}(\log(N))$ bits.
    \item (Seller's Work). It takes $\mathcal{O}(N)$ work for the Seller to compute $\kstar$ and $\mathcal{O}\big(N + \tfrac{\log N \log(1/\delta_s)}{\eps}\big)$ work to participate in the protocol.
\end{itemize}
\end{theorem}

Summarizing, the work the Seller needs to do to participate in the protocol is no larger than the work they need to do \emph{anyway} to find how many patients have the rare disease and compute $\sum_{x \in D}w(x)$. They need to perform one linear scan over the database which takes time $\cO(N)$ since $N \gg \log(N)/\eps$. Conversely, the Buyer needs to do very little work. In particular, they inspect $\lceil \log(1/\delta_s) / \log(1+\eps)\rceil$ elements which is much smaller than in random sampling. 

\begin{figure}[t]
\centering
\begin{minipage}[c]{0.55\textwidth}
\centering
% Table: inspections needed by random sampling (lower bound, Fact 1: (1/9) N log(1/(4 delta)) / (k* eps^2)) versus our protocol
% (upper bound, ceil(log(1/delta_s)/log(1+eps))); delta = delta_s = 1e-5 throughout.
\renewcommand{\arraystretch}{1.2}
\setlength{\tabcolsep}{7pt}
\small
\begin{tabular}{@{}rrrrr@{}}
\toprule
$N$ & $k^\star$ & $\eps$ & Random sampling & Our protocol \\
\midrule
$10^6$ & $10^4$ & $10\%$  & 11,252        & 121 \\
$10^6$ & $10^4$ & $1\%$   & 1,125,182     & 1,158 \\
$10^8$ & $10^5$ & $1\%$   & 11,251,813    & 1,158 \\
$10^9$ & $10^6$ & $0.1\%$ & 1,125,181,234 & 11,519 \\
\bottomrule
\end{tabular}

\end{minipage}\hfill
\begin{minipage}[c]{0.42\textwidth}
\centering
\includegraphics[width=\linewidth]{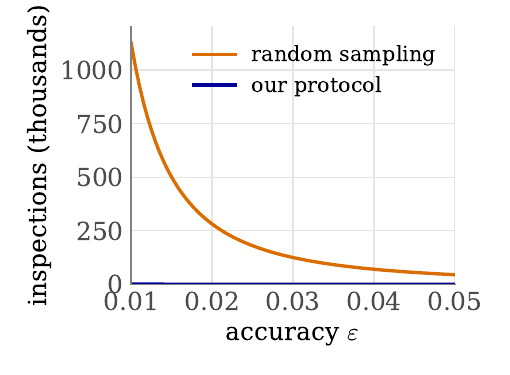}
\end{minipage}
\caption{Number of elements the Buyer must inspect to guarantee valid inferences for a dataset. Random sampling needs at least $\tfrac{1}{9}\, N \log(1/(4\delta))/(k^\star \eps^2)$ inspections (\cref{fact:random-lb}); our protocol needs at most $\lceil \log(1/\delta_s)/\log(1+\eps) \rceil$. Right: both quantities as a function of $\eps$ in the rare disease regime $k^\star = 0.01 N$ for $\eps$ between $1\%$ and $5\%$. The failure probabilities are set to $10^{-5}$ throughout.}
\label{fig:complexity}
\end{figure}

In fact, for the rare disease example where $\kstar=.01 N$ and $\eps=.01$, the Buyer only needs to inspect at most 1158 elements of the database instead of more than 1.1 million. See Figure~\ref{fig:complexity} for further comparisons. The number of inspections of our protocol is in fact essentially optimal as per the following lower bound.
\begin{theorem}
\label{thm:query_lower_bound}
Fix $\gamma \in (0,1)$. Any interactive proof system between possibly multiple provers and a verifier (Buyer) that inspects at most $q$ elements, distinguishes sets $S$ of size $\kstar$ from sets $S'$ of size $\kstar(1+\eps)$, and which has completeness $\delta_c$ and soundness $\delta_s$ must have the number of inspections $q$ satisfy
$$
    q>\gamma\kstar
    \qquad\text{or}\qquad
    q\ge
    \frac{\log(\delta_c/\delta_s)}{\log(1+\tfrac{\eps}{1-\gamma})}.
$$
\end{theorem}
In English, the number of elements inspected by the Buyer must scale with $\kstar$ or with $$\frac{\log(1/\delta_s)}{\log(1+\eps)}.$$ Since our protocol has perfect completeness, we set $\delta_c=1$. For databases where $N$ and $\kstar$ are very large, $\gamma \kstar \gg \log(1/\delta_s)/\log(1+\eps/(1-\gamma))$ even for small values of $\gamma$ (e.g. $\gamma = .01$) and the lower bound exactly matches the upper bound even to constants since $1/(1-\gamma)\approx 1$. In particular, our method uses $\log(1/\delta_s)/\log(1+\eps)$ many inspections and no mechanism can inspect fewer than $\log(1/\delta_s)/\log(1+1.01\eps)$ where 1.01 can be taken to be arbitrarily close to 1.

\subsection{Related Work}

Our work builds on a number of prior results within theoretical computer science. We discuss the most closely related ones and trace the intellectual history of the techniques used below.  

\paragraph{Tree-Based Protocols.} The binary tree protocol for approximate counting we use is very similar to the ``emulation tree'' construction from \citet{leshkowitz2018round}. Building on similar ideas present in earlier work \cite{goldreich2002laconic,Goldreich2016OnEI}, Leshkowitz studied the problem of converting interactive proofs with private randomness into protocols with public randomness and understanding the relationship between the randomness and round complexities in these conversions. In her emulation tree, the inner node counts intuitively correspond to the number of accepting paths in the private coin protocol. We repurpose the construction to compute a weighted count of the number of leaves in the subtree belonging to the set. 

The idea of choosing which node to visit proportional to its count as a method for approximate counting dates back at least to the work of Jerrum, Valiant, and Vazirani~\cite{jerrum1986random}. The conversion of private to public protocols by counting accepting paths was first considered in \citet{goldwasser1986private}.

\paragraph{IPPs.} Verifying that a database $D$ has a subset $S$ of size $\kstar$ is equivalent to an Interactive Proof of Proximity for the Hamming problem as introduced and studied in \cite{rothblum2013ipp}. In their work, Rothblum, Vadhan, and Wigderson develop a protocol that achieves an  additive guarantee of the form, $|\kstar -   \khat| \leq \eps N$, in which the verifier (Buyer) performs $\mathcal{O}(1/\eps)$ manual inspections. We upgrade this additive guarantee to a stronger multiplicative guarantee $\kstar (1- \eps) \leq \khat \leq \kstar(1 + \eps)$ without incurring any additional dependence on the size of the database $N$ or placing restrictions on $\kstar$. 
Following \cite{rothblum2013ipp}, there are a number of newer protocols \cite{arnon2024hamming,chaidos2024alba} where the verifier achieves a one-sided multiplicative estimate of the form $\khat \leq (1+\eps) \kstar$ while again only inspecting order $1/\eps$ elements. Our protocol is substantially simpler than those presented therein. Furthermore, by incorporating rationality and incentive design, we improve the one-sided estimate to a two-sided guarantee.

\paragraph{Rationality and Incentive Design.} Rationality in interactive proof systems was introduced and first studied by Azar and Micali \cite{azar2012rational}. In their work, they model an infinitely powerful and perfectly rational prover that always best responds to the verifier's challenges. Under this unverifiable assumption, they show that, by paying the prover using a proper scoring rule, one can exactly count the number of satisfying assignments to any Boolean formula and hence solve any problem in $\#P$. A core limitation of this approach is that unlike traditional interactive protocols, \emph{ex-post}, there is no unconditional guarantee of correctness. If rationality were a poor assumption, there is no sense in which the verifier can trust the answer they received. 

In light of all this prior work, our core contribution is to combine rationality and interaction to achieve a verifiable rational proof that satisfies a ``best of both worlds'' property. Interaction guarantees that after the proof, the Buyer (verifier) has strong \emph{ex-post} guarantees and can always trust that $\kstar \geq \khat /(1+ \eps)$. Incentive design turns the one-sided guarantee from interaction into a two-sided guarantee where $\khat \geq \kstar$.

\paragraph{AI Safety.} Our work also contributes to the emerging theoretical literature on AI safety. In particular, our mechanism can be used to rigorously verify data generated by an untrustworthy AI agent. In this setting, the agent generates the data and also plays the role of the prover or Seller. Recently, \citet{chen2026debate} introduced a different interactive proof system for verifying sets determined via approximate oracles. When specialized to our approximate counting setting, their results yield an additive rather than multiplicative error guarantee.

\section{Applications}
\label{sec:applications}
\begin{figure}[t]
\centering
% Figure: application domains for the auditing protocol, drawn as a TikZ table.
% Columns: icon + domain | problem description | audit complexity (why checking one element is hard).
\begin{tikzpicture}[
  x=1cm, y=1cm, font=\small,
  hdr/.style={font=\small\bfseries, anchor=center, text=black},
  cell/.style={anchor=west, align=left, font=\footnotesize, text=black!80, inner sep=0pt},
  dom/.style={anchor=west, align=left, font=\small\bfseries, text=black!75, text width=3.3cm, inner sep=0pt},
  badge/.style={circle, fill=#1!15, text=#1, minimum size=1.15cm, inner sep=0pt, font=\LARGE},
]
\colorlet{seller}{blue!60!black}
\colorlet{buyer}{orange!85!black}
\colorlet{inS}{green!60!black}

% column x-positions and widths
\def\xbadge{0.6}   \def\xdom{1.45}   \def\xdesc{5.0}   \def\xhard{10.7}
\def\wdesc{5.3cm}  \def\whard{5.1cm} \def\wtot{15.8}
\def\rowh{1.85}

% header
\fill[seller!10, rounded corners=3pt] (0, 0.45) rectangle (\wtot, -0.35);
\node[hdr] at ({(\xdom+\xdesc)/2 - 0.15}, 0.05) {Application domain};
\node[hdr] at ({\xdesc + 5.3/2}, 0.05) {Problem description};
\node[hdr] at ({\xhard + 5.1/2}, 0.05) {Audit challenge};

% one row: [#1 row height, default \rowh] #2 color, #3 icon, #4 domain, #5 description, #6 audit challenge
\newcounter{approw}
\xdef\ycur{-0.35}   % bottom of the previous row
\newcommand{\approw}[6][\rowh]{%
  \stepcounter{approw}%
  \pgfmathsetmacro{\yc}{\ycur - #1/2}%
  \ifodd\theapprow\else
    \fill[black!4, rounded corners=3pt] (0, \ycur) rectangle (\wtot, \ycur - #1);
  \fi
  \node[badge=#2] at (\xbadge, \yc) {#3};
  \node[dom] at (\xdom, \yc) {#4};
  \node[cell, text width=\wdesc] at (\xdesc, \yc) {#5};
  \node[cell, text width=\whard] at (\xhard, \yc) {#6};
  \pgfmathsetmacro{\ynext}{\ycur - #1}\xdef\ycur{\ynext}%
}

\approw{seller}{\faRobot}{Chatbot Safety}
  {A vendor claims that at least $99\%$ of a chatbot's logged conversations meet safety and quality standards.}
  {Rigorously verifying a single chat transcript requires a human to read it in full.}
\approw{inS}{\faNotesMedical}{Medical Data}
  {A data vendor claims that at least $\khat$ records in a patient database carry a particular rare disease.}
  {Confirming a diagnosis requires a clinician to review notes, lab results, or imaging for that patient.}
\approw{seller}{\faHospital}{Healthcare \\Reimbursements}
  {A hospital submits claims for federal reimbursement for having spent $\sum_{x \in D} w(x)$ dollars on patient care.}
  {Validating any one expense claim requires inspecting clinical records against invoices and reimbursement rules.}
\approw{buyer}{\faAd}{Ad Auctions}
  {An advertising platform claims that it delivered many ads to high-value customers.}
  {The number of impressions is typically large and value is hard to verify.}
\approw{inS}{\faLeaf}{Carbon\\Credits}
  {A firm claims that its documented actions removed at least $C$ tons of $\mathrm{CO}_2$, qualifying it for tax credits.}
  {Checking the authenticity of each action requires site visits and review of technical documents.}
\approw[2.4]{seller}{\faCalculator}{Optimization, Boolean \\ Satisfiability}
  {A user wants to understand the number of satisfying assignments to a Boolean formula, or that $x^\star$ is in the top $1\%$ of solutions to an optimization problem.}
  {Checking one assignment is cheap, but there are exponentially many, so no party can enumerate them.}
\end{tikzpicture}
\caption{A table of potential applications for the auditing protocol we introduce.}
\label{fig:applications}
\end{figure}

In this section, we give an overview of a number of possible applications for our auditing protocol. All of these share a few unifying threads:
\begin{enumerate}
    \item First, there is a large database or universe of elements $D$.
    \item Each element is associated with a weight $w(x) \geq 0 $ and the parties have an economic interest in certifying that the  sum of the weights $\sum_{x \in D} w(x)$ is large. In the special case where $w(x)$ is binary, the Buyer wants to verify the size of a set $S = \{x \in D: w(x) = 1\}$ satisfying a particular property (e.g. having a rare disease).
    \item  Most importantly, auditing whether the weight $w(x)$ associated with any element $x$ is correct requires potentially expensive, manual human oversight.
\end{enumerate}

\paragraph{Enabling Value-Based Service Contracts.} We start by describing how the protocol enables new ways of establishing contracts for data transactions. Currently, most AI products operate on a fee-for-service model. Customers pay companies based on usage or tokens, but cannot  credibly contract on the quality of the services received. We argue that, paralleling recent developments in healthcare where insurers pay providers based on patient outcomes rather than quantity of provided services \cite{porter2010value}, efficient verification protocols like ours enable a new class of value-based contracts for a wide range of services. 

For instance, using this verification protocol, consumers can write contracts where vendors are paid proportional to the number of chatbot interactions that meet safety and quality bars. Here the rational Seller is the company building the chatbot aiming to maximize their revenue and the Buyer is the client who is receiving the service. The interactive proof system we develop herein enables the Buyer to reliably inspect that a large number of the chat transcripts pass a quality bar while only inspecting a small number of conversations. 

For instance, they can verify that out of a history of a million conversations, nine hundred thousand meet informally described standards while only carefully reading a few hundred conversations.
The interactivity of the protocol also guarantees that they can never be convinced of an overclaim and end up overpaying for the service.

\paragraph{Improving Bureaucratic Audits.} In the previous example, safety and quality can be thought of as a binary predicate where each element $x$ in $D$ does or does not meet the bar. As discussed previously, our protocol works just as well for settings where each element $x$ in the database has a nonnegative, real-valued weight $w(x)$ associated with it. The Seller can convince a Buyer that the sum of the weights $\kstar = \sum_{x\in D} w(x)$ is correct with minimal inspections. The fact that we achieve a multiplicative error guarantee, $(1-\eps)\kstar \leq \khat \leq (1+\eps) \kstar$, without dependence on $\kstar$ or $N$ is crucial to make the protocol practical. 

This weighted sum protocol is particularly useful for domains like healthcare. Consider a hospital that submits a request for reimbursement to the federal government. As evidence, they submit a dataset of patients, where each patient has a number $w(x)\geq0$ detailing their costs, and a set of documents proving that those costs are justified. Our protocol enables the government to check that the total sum of expenditures across millions of patients is correct to $1\%$ error while only carefully inspecting about 1000 records. 

Paralleling this healthcare example, climate concerns have led to the development of carbon credit markets where firms are compensated for reducing their $\mathrm{CO}_2$ footprint. A core limitation of these markets is that it is hard to verify the authenticity of a firm's actions. These limits have led to large-scale fraud schemes in which firms receive payments for actions they did not perform~\cite{zeit2023gruengetarnt}. In this setting, the Seller is the firm seeking payment who submits a database of actions with their associated $\mathrm{CO}_2$ impact. The Buyer is the government who wants to verify that the sum of carbon removed is correct while inspecting the minimal number of records. This exactly matches the framing that the Seller aims to maximize revenue and convince the Buyer of as large a $\khat$ as possible, while the Buyer uses interaction to guard against overclaims.  

\paragraph{Delegating Incentives.} Our protocol also enables a user to verify that an agent to which they delegated their decisions acted appropriately on their behalf. Consider, for instance, a repeated ad auction setting. A user pays a platform to deliver ads on their system. Each ad has an associated value $v_i \geq 0$. The Buyer can use the protocol to verify that the total utility $\kstar = \sum_{i=1}^N v_i$ across $N$ ad impressions is large, while paying the platform proportional to the value $\khat$ that they can prove.\footnote{Here, we note that other payment rules beyond the $P(\khat) \propto \log(\khat)$ we consider achieve similar end-to-end guarantees and may be more appropriate in this setting.}  In current implementations of online ad marketplaces, advertisers have no method of efficiently verifying that the algorithms making bids on their behalf acted as true fiduciaries. Our protocol provides a potential solution to this problem.

% \paragraph{Verifying AI Agents.} On a similar note to verifing quality and safety of chatbot transcripts, the protocol can be used to check that actions performed by an agent adhere to a user specified contract. Consider, for example, writing a specific

\section{Further Improvements and Practical Considerations}

\paragraph{Commitment Schemes.} One way to understand the theoretical setup for the protocol is that, before the Buyer and the Seller engage in conversation, the data is locked in a sealed vault. The goal of the interaction is for the Seller to convince the Buyer that the data is of high quality while removing as few elements as possible from the vault.

Of course, in practice, no such vault exists. Consequently, there is the potential risk that the Seller engages in an honest conversation with the Buyer, the Buyer accepts, and then the Seller sends them a totally fabricated dataset: a lie that the Buyer will never notice since they only saw a tiny fraction of all the rows.

Thankfully, in practice, there is an easy way to address this issue via well-studied cryptographic primitives. More specifically, the Buyer can ask that the Seller use a commitment scheme known as a Merkle tree, which enables the Buyer to verify whether the data was tampered with after the fact. The main limitation to using these schemes is that soundness is now computational instead of information-theoretic. Whereas the protocol discussed initially is secure even against Sellers who have infinite computational power, commitment schemes rely on computational hardness assumptions. 

\paragraph{Reducing the Round Complexity.} Given that computational assumptions are inevitable in practice, we can use them to reduce the number of rounds in the protocol. As stated in Section~\ref{sec:protocol}, the Buyer performs $m = \lceil \log(1/\delta_s)/\log(1+\eps) \rceil$ many inspections where each inspection involves $\log(N)$ many messages to descend the tree. If we require the Seller to use a Merkle tree, we can simulate the entire protocol using the same amount of total randomness, but now over only a constant number of rounds. We sketch the main ideas below.  A full description together with a proof of correctness may be found in the appendix.

\begin{enumerate}
    \item The Seller announces the claim $\khat$, and sends over the root of the Merkle tree that commits to the entire binary tree they construct. 
    \item The Buyer sends over $m$ numbers drawn uniformly from the interval $[0,\khat)$.
    \item Using the random numbers, the Seller simulates the adaptive protocol and sends over the $m$ many leaf nodes the Buyer would have inspected.
    \item Having received these rows of the database, the Buyer checks their authenticity using the Merkle tree and then verifies whether the claimed weight $w(x)$ for each element is correct. They accept the Seller's claims if all the tests pass and reject otherwise. 
\end{enumerate}

Recall that in the normal protocol, the Buyer and Seller descend the tree over $\log(N)$ many rounds. At each round, the Buyer chooses the right child of the current node with probability equal to the claimed count $\khat_R / (\khat_R + \khat_L)$ and the left node with 1 minus this amount. The key insight is that each random number sent over in step 2 can be used to simulate an entire traversal of the tree. By sending all the numbers in one round, the Buyer and Seller can simulate all $m = \lceil \log(1/\delta_s)/\log(1+\eps) \rceil$ inspections in parallel rather than sequentially.

Very briefly, the idea behind the construction is the following. Starting at the root with a
random number $u$, descend to the left child if the number (ticket) is smaller than the claimed count of the child: $u<\khat_L$. Otherwise, descend to the right child and replace $u$ by
$u-\khat_L$.

At the root node, $u$ is uniform over $[0,\khat)$. Provided the child counts sum to
$\khat$, the ticket goes left with probability
$\khat_L/\khat$ and right with probability $\khat_R/\khat$.
Conditional on going left, it is uniform over
$[0,\khat_{L})$. Conditional on going right, since we subtract by
$\khat_L$, the ticket is now uniform over $[0,\khat_R)$.
Thus, the same property holds at the next node. By induction, we get that the distribution over random paths in this protocol is the same as in the multiround protocol we discussed previously.

Using software, the Buyer can check that every returned path is authentic with respect to the Seller's commitment, and then manually inspect the truth of the leaf nodes. 

\section{Conclusions}

While breakthroughs in algorithms, machine learning, and software have led to an unprecedented capacity to process huge amounts of data, our ability to reliably probe their quality and authenticity has thus far significantly lagged behind. Given the economic incentives at play, the inability to verify quality has raised validity and trust issues across both commercial and scientific applications.  In this work, we develop a new protocol that empowers individuals to efficiently verify that datasets meet specific quality standards and in doing so enables new forms of data transactions and auditing mechanisms across a number of domains. 

We view this work as very much the start of a broader research agenda that leverages ideas from cryptography, theoretical computer science, and mechanism design to develop rigorous foundations for trustworthy data science. A large part of this research relies on recognizing how data analysis does not happen in a vacuum, but is rather subject to economic and social pressures that raise new questions and concerns to guard against. One particularly interesting area of research is how to verify that AI agents act as true fiduciaries and reliably represent the user's interests. Much in the same way that notions of ``secrecy'' and ``secure communication'' were formalized into technical, actionable definitions during the 1980s, we hope future work will address newfound concerns for the data economy.

\section*{Acknowledgments}
JCP is supported in part by an AI2050 Early Career Fellowship.

\begingroup
\footnotesize
\printbibliography
\endgroup

\appendix

\section{Proof of Fact~\ref{fact:random-lb}: Lower Bound for Random Inspections}
\label{app:random-lb}
\newcommand{\Ber}{\mathrm{Ber}}
The fact comes from standard sample size lower bounds from the
hypothesis testing literature. We include a short proof for completeness.
The random audit estimator sets
\begin{align*}
    \khat = N \widehat{\mu} \quad \text{where} \quad
    \widehat{\mu} = \frac{1}{n} \sum_{i=1}^n 1\{x_i \in S\},
\end{align*}
where the $x_i$ are sampled independently and uniformly from the database.
Let $\mu^\star = \E[1\{x_i \in S\}] = \kstar/N$.
Achieving multiplicative error $\eps$, meaning
$|\khat-\kstar|\leq\eps\kstar$, is equivalent to guaranteeing that
$|\widehat{\mu}-\mu^\star|\leq\eps\mu^\star$.

Now consider a different database where $|S|$ is slightly smaller:
$k' = |S| = \lfloor(1-2\eps)\kstar\rfloor$.
The intervals of valid multiplicative estimates for these two cases
are disjoint, since
$(1+\eps)k' < (1-\eps)\kstar$.

If the random auditing procedure uses the same number $n$ of samples
and succeeds with probability at least $1-\delta$ in both cases,
it must also distinguish between two Bernoulli distributions with
means $p=\kstar/N$ and $q=k'/N$, with error probability at most
$\delta$ under either hypothesis.

Following the argument in the proof of
\cite[Fact~5]{canonne2022short}, the Bretagnolle--Huber inequality
$d_{\mathrm{TV}}(P,Q)^2 \leq 1 - e^{-\mathrm{KL}(Q\|P)}$ applied to the
product distributions of the $n$ samples, together with
$d_{\mathrm{TV}} \geq 1-2\delta$ and $1-(1-2\delta)^2 \leq 4\delta$, gives
$n \geq \log(1/(4\delta)) / \mathrm{KL}(\Ber(q)\|\Ber(p))$. Using
$\mathrm{KL}(\Ber(q)\|\Ber(p)) \leq \chi^2(\Ber(q)\|\Ber(p)) = (p-q)^2/(p(1-p))$,
the number of samples must satisfy
\begin{align*}
    n \geq \frac{p(1-p)}{(p-q)^2}
    \log\left(\frac{1}{4\delta}\right).
\end{align*}
Since $\kstar\leq N/2$ and $\eps\kstar\geq100$, we have
$p\leq1/2$ and
$p-q\leq2\eps p+1/N\leq2.01\eps p$.
Substituting and simplifying gives
\begin{align*}
    n
    \geq \frac{1}{2(2.01)^2}\frac{N}{\kstar}
    \frac{\log(1/(4\delta))}{\eps^2}
    \geq \frac{1}{9}\frac{N}{\kstar}
    \frac{\log(1/(4\delta))}{\eps^2}.
\end{align*}

\section{Proof of Theorem~\ref{theorem:correctness}: Protocol Correctness}
\begin{proof}
We prove each statement separately.

\emph{Completeness.} The proof of completeness follows directly from the protocol since the Seller will deterministically pass all of the inspections. 

\emph{Soundness.} Let $\kstar_v$ be the weighted sum of the leaves for the subtree rooted at an internal node $v$
\begin{align*}
    \kstar_v = \sum_{x: x \text{ is a leaf of subtree with root } v} w(x)
\end{align*}
Likewise, let $\khat_v$ be the claimed weight of all of the leaves rooted at $v$. Under truthful reporting, $\khat_v = \kstar_v$. The key insight is that conditional on arriving at a node $v$ and the Seller claiming a positive weight $\khat_v > 0$, the probability of the Seller passing the Buyer's inspection is at most $\kstar_v / \khat_v$,
\begin{align*}
    \Pr[\text{accept}|\kstar_v, \khat_v] \leq \frac{\kstar_v}{\khat_v}.
\end{align*}

The proof follows by induction starting at the bottom of the tree. Starting with the base case, at the last layer if $\khat_v> 0$, the protocol accepts if and only if $\khat_v=\kstar_v$. Hence, $\Pr[\text{accept}|\kstar_v, \khat_v] \leq \kstar_v /\khat_v$.  In the internal layers, the protocol rejects if $\khat_R +\khat_L \neq \khat_v$. Therefore, 
\begin{align*}
    \Pr[\text{accept}|\kstar_v, \khat_v]  &= \frac{\khat_L}{\khat_v}\Pr[\text{accept}|\kstar_L, \khat_L] + \frac{\khat_R}{\khat_v} \Pr[\text{accept}|\kstar_R, \khat_R] \\ 
    & \leq  \frac{\khat_L}{\khat_v} \cdot \frac{\kstar_L}{\khat_L} + \frac{\khat_R}{\khat_v} \cdot \frac{\kstar_R}{\khat_R} \\
    & = \frac{\kstar_L + \kstar_R}{\khat_v} \\
    & = \frac{\kstar_v}{\khat_v}
\end{align*}
The first equality follows directly from the protocol since the Buyer chooses the next node using the claimed weights. The second line follows from the inductive hypothesis, and the last equality follows from the fact that $\kstar_L + \kstar_R = \kstar_v$ by definition.

Notice that at the root node $v$, $\khat_v$ is equal to the initial claim $\khat$ and $\kstar_v$ is equal to the true $\kstar$. Therefore, $\Pr[\text{accept}|\kstar, \khat] \leq \kstar /\khat$. For $\khat \geq (1+\eps)\kstar$, this is at most $1/(1+\eps)$. The soundness claim then follows from amplifying the probability via repetition. 

\emph{Rationality.} Following our earlier observation that the costs are independent of the report, we normalize costs so that $C(\khat)=\alpha$. Under truthful reporting, the Buyer always accepts, hence 
\begin{align*}
    U(\kstar) = \log(\kstar) + 2
\end{align*}
A rational Seller never underreports $\khat < \kstar$ since $P(\khat)$ is strictly increasing in $\khat$ and truthful reporting is accepted with probability 1. Lastly, the cost $\alpha$ is incurred whether or not the Buyer accepts, so if the Seller reports $\khat > \kstar$, by the soundness argument their expected utility is
\begin{align*}
    \E[U(\khat)] \;&=\; \Pr[\text{accept}|\khat, \kstar]\,(2 + \log(\khat) + \alpha) - \alpha \\
    &\leq\; \Pr[\text{accept}|\khat, \kstar]\,(2 + \log(\khat)) \;\leq\; \frac{\kstar}{\khat}(\log(\khat) + 2)
\end{align*}
Overreporting is irrational since 
\begin{align*}
    2 + \log(\kstar) \geq \frac{\kstar}{\khat}(2 + \log(\khat))
\end{align*}
for all $\kstar \geq 1$ and $\khat \geq \kstar$.
\end{proof}

\section{Proof of Theorem \ref{thm:query_lower_bound}: Inspection Lower Bound}

In this section, we establish the proof of the query lower bound, highlighting how the protocol we design cannot be improved even if we allow the verifier (Buyer) to interact with multiple provers. Similar lower bounds have appeared previously in the literature that apply to a setting with a single prover (see e.g.~\cite{rothblum2013ipp}). We opt to show our own for the sake of completeness of the presentation.

Let $D$ be a universe of size $N$. A verifier $V^S(P; r)$ with oracle access to $S \subseteq D$ is a $q$-query verifier if for every choice of random coins $r$ and against every (multiple) prover
strategy $P$, it makes at most $q$ membership queries to its oracle to $S$.

Given some alphabet $\Sigma$, a prover strategy $P$ is a function from $\Sigma^*$ to $\Sigma^*$. Restating the earlier concepts in this language, we say that a protocol has completeness $\delta_c$ and soundness $\delta_s$ if:

\begin{itemize}
    \item For every set $S\subseteq D$ with $|S|\geq M$, there is a prover
    strategy $P_S$ such that 
  $$\Pr_r[V^S(P_S; r) \text{ accepts}] \ge \delta_c.$$
    \item For every set $S\subseteq D$ with $|S|\leq L$ and every prover strategy $P$
$$\Pr_r[V^S(P; r) \text{ accepts}] \leq \delta_s.$$
\end{itemize}

Define $\rho\coloneqq (M-L)/L$. The main claim is that for any $\gamma \in (0,1)$, any $q$-query strategy with $q \leq \gamma L$, completeness $\delta_c$, and soundness $\delta_s$ must have $$q \geq \frac{\log(\delta_c/\delta_s)}{\log(1+\tfrac{\rho}{1-\gamma})}.$$

\begin{lemma}
\label{lem:survival}
Let $B$ be a set of size $M$, and let $A$ be a uniformly random subset of
$B$ of size $L$. If $W\subseteq B$ has size $t\le \gamma L$ for some $\gamma \in (0,1)$, then
$$
    \Pr_A[W\subseteq A]
    \ge
    \left(1+\tfrac{\rho}{1-\gamma}\right)^{-t}.
$$
\end{lemma}

\begin{proof}
Since $A$ has size $L$ and $B$ has size $M$, there are $\binom{M}{L}$ choices for $A$. If $A$ contains $W$ (where $|W|=t$), there are $t$ choices in $A$ that have been fixed. That is, there are $\binom{M-t}{L-t}$ many possible subsets $A$ that contain $W$. Expanding out the definition of the binomial coefficient and simplifying, we have that
$$
   \Pr_A[W\subseteq A]
    =
    \prod_{j=0}^{t-1}\frac{L-j}{M-j}
    =
    \prod_{j=0}^{t-1}
    \left(1+\frac{M-L}{L-j}\right)^{-1}.
$$
Since $t\le \gamma L$, we have $L-j\ge (1-\gamma)L$ for every $j<t$, so every factor satisfies
$$
    \frac{M-L}{L-j}
    \le
    \frac{M-L}{(1-\gamma)L}
    =
    \frac{\rho}{1-\gamma}.
$$
Therefore
$$
    \Pr_A[W\subseteq A]
    \ge
    \left(1+\tfrac{\rho}{1-\gamma}\right)^{-t}.
$$
\end{proof}

\begin{theorem}[Membership-query lower bound]
\label{thm:query_lower_bound_general}
Let $V$ be a $q$-query verifier that distinguishes
sets $S$ of size $L$ from sets of size $M>L$, with completeness $\delta_c$ and
soundness $\delta_s$ where $\delta_s<\delta_c$. Then, for any $\gamma \in (0,1)$,
$$
    q>\gamma L
    \qquad\text{or}\qquad
    q\ge
    \frac{\log(\delta_c/\delta_s)}{\log(1+\tfrac{\rho}{1-\gamma})},
$$
where $\rho = (M-L)/L$.
\end{theorem}

\begin{proof}
Assume $q \le \gamma L$. Let $S$ be a subset of $D$ of size $M$. By completeness, there exists a prover strategy $P_S$ such that the verifier accepts with probability at least $\delta_c$. 
\begin{equation}
    \Pr_r[V^S(P_S; r) \text{ accepts}] \ge \delta_c. \label{eq:completeness_bound}
\end{equation}
Now let $L<M$ and recall $\rho=(M-L)/L$. We will show that if $q < \log(\delta_c/\delta_s)/\log(1+\tfrac{\rho}{1-\gamma})$, then there exists a set $A_\star$ of size $L$ on which soundness fails. Hence, $q$ must be at least $\log(\delta_c/\delta_s)/\log(1+\tfrac{\rho}{1-\gamma})$. 

Given the prover strategy $P_S$ and randomness $r$, define $W_r$ to be the set of elements queried by the verifier during the interactive protocol that belong to the set $S$. Note that for any set $A \subseteq S$,
\begin{equation}
    \text{If } V^S(P_S; r) \text{ accepts and } W_r \subseteq A, \text{ then } V^A(P_S; r) \text{ accepts.} \label{eq:indistinguishability}
\end{equation}
In particular, if $W_r \subseteq A$, then the oracle for $A$ will answer ``yes'' to all queries in $W_r$. Furthermore, any queries made outside of $S$ are answered ``no'' by both oracles (since $A \subseteq S$). Therefore, if $W_r \subseteq A$, the verifier receives the exact same sequence of answers when it is given oracle access to $S$ and $A$. Since the randomness $r$ is identical, the verifier's final decision must be identical. 

To show that $A_\star$ exists, we use the probabilistic method. Let $A$ be a random subset of $S$ of size $L$. Using the law of total probability over $r$,
\begin{align*}
    \Pr_{r, A}[V^A(P_S; r) \text{ accepts}] 
    &\ge \sum_{r \text{ s.t. } V^S(P_S;r) \text{ accepts}} \Pr[R=r] \cdot \Pr_A[V^A(P_S; r) \text{ accepts}] \\
    &\ge \sum_{r \text{ s.t. } V^S(P_S;r) \text{ accepts}} \Pr[R=r] \cdot \Pr_A[W_r \subseteq A] \tag{by \eqref{eq:indistinguishability}}
\end{align*}

Since the verifier can only make $q$-many queries to the oracle, $|W_r| \le q \le \gamma L$. Consequently, Lemma~\ref{lem:survival} guarantees that $\Pr_A[W_r \subseteq A] \ge (1+\tfrac{\rho}{1-\gamma})^{-q}$ for every specific query set $W_r$. Hence,
\begin{align*}
    \Pr_{r, A}[V^A(P_S; r) \text{ accepts}] 
    &\ge \sum_{r \text{ s.t. } V^S(P_S;r) \text{ accepts}} \Pr[R=r] \cdot (1+\tfrac{\rho}{1-\gamma})^{-q} \\
    &= (1+\tfrac{\rho}{1-\gamma})^{-q} \cdot \Pr_r[V^S(P_S; r) \text{ accepts}] \\
    &\ge \delta_c \cdot (1+\tfrac{\rho}{1-\gamma})^{-q} \tag{by \eqref{eq:completeness_bound}}
\end{align*}
Therefore, there exists at least one set $A_\star$ of size $L$ such that 
\begin{align*}
    \Pr_{r}[V^{A_\star}(P_S; r) \text{ accepts}] \geq \delta_c \cdot (1+\tfrac{\rho}{1-\gamma})^{-q}.
\end{align*}
However, by assumption, the protocol is $\delta_s$-sound. Since $|A_\star|\leq L$, it must be the case that  
\begin{align*}
\Pr_{r}[V^{A_\star}(P_S; r) \text{ accepts}] \leq \delta_s.
\end{align*}
If the number of queries $q < \log(\delta_c/\delta_s)/\log(1+\tfrac{\rho}{1-\gamma})$, we arrive at a contradiction. In particular, rearranging this inequality, $\delta_c (1+\tfrac{\rho}{1-\gamma})^{-q} > \delta_s$. This means that the verifier would accept the set $A_\star$ of size $L$ with probability strictly greater than $\delta_s$ which violates the soundness guarantee. Therefore, it must be the case that $q \geq \log(\delta_c/\delta_s)/\log(1+\tfrac{\rho}{1-\gamma})$.
\end{proof}

To recover the statement in the main body, note that if we set $M=(1+\eps)L$ then this means that deciding between $|S|\leq L$ or $|S| \geq (1+\eps)L$ requires $q$ to be at least $\log(\delta_c/\delta_s)/\log(1+\tfrac{\eps}{1-\gamma})$. 

\section{Further Details on Merkle Tree Implementation}
\label{app:merkle}

In this section, we provide a full description of the Merkle tree implementation described at the end of the main body and prove that it retains the soundness of the original interactive protocol up to an additive term that is negligible in the security parameter. Throughout, $d = \lceil \log N \rceil$ is the depth of the tree and $m = \lceil \log(1/\delta_s)/\log(1+\eps) \rceil$ is the number of inspections. We assume that the weights $w(x)$, and hence all of the counts in the tree, are nonnegative numbers that can be represented with $B$ bits.

\paragraph{Merkle Trees.} A hash family $\{H_s\}_{s \in \{0,1\}^\lambda}$ with $H_s : \{0,1\}^* \to \{0,1\}^\lambda$ is collision resistant if no probabilistic polynomial-time algorithm, given a uniformly random key $s$, outputs a pair $a \neq b$ with $H_s(a) = H_s(b)$ except with probability $\mathrm{negl}(\lambda)$, where $\mathrm{negl}(\lambda)$ denotes a function that is smaller than every inverse polynomial in $\lambda$ (for $\lambda$ large enough). Once the key $s$ is fixed, we adopt the shorthand $H$ for $H_s$. 

Let $T$ be the labeled binary tree of \cref{sec:protocol}: a complete binary tree of depth $d$ whose leaves hold the elements $x \in D$ and where every internal node $v$ has a count $\khat_v \geq 0$. We write $\khat(T)$ for the claimed weight of the root node and $\kstar(T) = \sum_{x \in D} w(x)$ for the true weight. 

The Merkle tree of $T$ assigns the hash $c_x = H(0, x, \khat_x)$ to the leaf holding $x$ and the hash $c_v = H(1, \khat_v, \khat_L, c_L, \khat_R, c_R)$ to each internal node $v$ with children $L$ and $R$. The root hash $c_{\mathrm{root}}$ is the Seller's commitment to $T$. Since the counts are hashed along with the elements, and each node's hash covers the counts of its children, the commitment binds the Seller both to the dataset and to every claim they make about it. 

For a leaf node corresponding to an element $x\in D$, let $v_0, v_1, \ldots, v_d$ be the path from the root $v_0$ to that leaf $v_d$, and for $i < d$ let $s_i$ be the sibling of $v_{i+1}$, that is, the child of $v_i$ that lies off the path. An opening of the leaf with element $x$ is the tuple $\pi = \big(x, (\khat_{v_i})_{i=0}^{d}, (\khat_{s_i}, c_{s_i})_{i=0}^{d-1}\big)$. It contains the element $x$, the claimed counts along the path, and the claimed counts and hashes of the siblings of the nodes along the root-to-leaf path. 

To verify the authenticity of the opening, given $\pi$, the Buyer recomputes the hashes along the path. Starting at the bottom of the tree, they set $c'_{v_d} = H(0, x, \khat_{v_d})$ and then, for $i = d-1, \ldots, 0$, they compute $c'_{v_i} = H(1, \khat_{v_i}, \khat_{v_{i+1}}, c'_{v_{i+1}}, \khat_{s_i}, c_{s_i})$ if $v_{i+1}$ is the left child of $v_i$ and $c'_{v_i} = H(1, \khat_{v_i}, \khat_{s_i}, c_{s_i}, \khat_{v_{i+1}}, c'_{v_{i+1}})$ if it is the right child. The opening is valid if the values match up at the root node $c'_{v_0} = c_{\mathrm{root}}$. An opening can be represented with $\cO(d(\lambda + B))$ bits and is checked with $d + 1$ hash evaluations.

\paragraph{The Constant-Round Protocol.} The Seller constructs a labeled tree $T$ with root count $\khat$, as in \cref{sec:protocol}. The parties then exchange four messages.
\begin{enumerate}
    \item The Buyer samples a key $s \in \{0,1\}^\lambda$ uniformly at random and sends it to the Seller. This fixes the hash function $H = H_s$.
    \item The Seller computes the Merkle tree of $T$ and sends the claim $\khat$ and the commitment $c_{\mathrm{root}}$.
    \item The Buyer sends $m$ tickets $u_1, \ldots, u_m$ drawn independently and uniformly from $[0, \khat)$.
    \item The Seller sends $m$ openings $\pi_1, \ldots, \pi_m$, where $\pi_j$ is the opening of the leaf at the end of the path selected by $u_j$. Each opening includes an element $x_j$ of the database corresponding to the leaf node of the path. 
\end{enumerate}

The openings tell the Buyer which elements to inspect. For each $j \in [m]$, the Buyer checks that $\pi_j$ is valid, that its root count $\khat_{v_0}$ equals $\khat$, that $\khat_{v_{i+1}} + \khat_{s_i} = \khat_{v_i}$ for every $i < d$, and that the path $v_0, \ldots, v_d$ is the one selected by $u_j$ under these counts. As per the discussion in the main body, each number $u_j$ indicates a unique path. Starting at the root with $u = u_j$, at an internal node $v$ with children $L$ and $R$ the path moves to $L$ if $u < \khat_L$, and otherwise moves to $R$ and $u$ is replaced by $u - \khat_L$. After $d$ steps the path ends at the leaf holding $x_j$.

Given all $m$ paths, the Buyer first verifies the authenticity of each path using the hash function as described above. Then, they manually inspect that the element of the database $x_j$ has the correct weight $\khat_{v_d} = w(x_j)$. The Buyer accepts, pays the Seller, and receives the dataset if all $m$ openings pass the authenticity and membership checks. Having received the dataset, the Buyer can then additionally verify the authenticity of all $N$ elements.

We prove that this Merkle tree implementation is correct and computationally sound as per the following theorem.

\begin{theorem}[Constant-Round Protocol]
\label{thm:merkle}
Suppose the hash family is collision resistant and $N$ and $m$ are polynomial in $\lambda$. The following statements are true regarding the constant-round protocol.
\begin{itemize}
    \item (Perfect Completeness). If the Seller is honest and reports $\khat = \kstar$ as well as all of the counts $\khat_v$ truthfully, then the Buyer accepts the claim with probability 1.
    \item (Computational Soundness). If the Seller is a probabilistic polynomial-time algorithm, the probability that the Buyer accepts an inflated claim $\khat \geq (1+\eps)\kstar$ is at most $\delta_s + \mathrm{negl}(\lambda)$.
    \item (Round and Communication Complexity). The parties exchange $4$ messages. These messages contain $\cO\big(\tfrac{\log N \log(1/\delta_s)}{\eps}(\lambda + B)\big)$ bits in addition to the $\lceil \log(1/\delta_s)/\log(1+\eps) \rceil$ elements the Buyer manually inspects. The Buyer performs $\cO\big(\tfrac{\log N \log(1/\delta_s)}{\eps}\big)$ hash evaluations, and the Seller performs $\cO(N)$ hash evaluations.
\end{itemize}
\end{theorem}

\begin{proof}
\emph{Completeness.} An honest Seller's tree has consistent counts and correct leaf counts, so every selected path passes and completeness follows from the same argument as before.

\emph{Soundness.} The key idea is that the Merkle tree forces the Seller to commit to the underlying data structure. If the Seller cannot falsify parts of the data structure, then soundness follows from the original soundness proof since the Merkle tree mechanism exactly mimics the original protocol. 

In more detail, if all of the authenticity checks for the openings pass, then with probability $1-\mathrm{negl}(\lambda)$, the contents of all of the openings correspond to a single binary tree $T$. This commitment happens before any of the random numbers specifying the paths down the tree are chosen. Furthermore, by the inductive argument presented in the main body, the distribution over paths down the tree generated by the random numbers $u_j$ is exactly identical to the distribution over random paths in the original protocol. By a union bound argument, the soundness of the protocol is bounded by the likelihood the Seller can find a hash collision (which is at most $\mathrm{negl}(\lambda)$) plus the soundness of the original protocol (which we proved is $\delta_s$).

\emph{Complexity.} The first message has $\lambda$ bits, the second has $B + \lambda$ bits, and the third has $mB$ bits. The fourth consists of $m$ openings of $\cO(d(\lambda + B))$ bits each, together with the $m$ inspected elements. The Buyer checks each opening with $d + 1$ hash evaluations, and the Seller computes one hash per node of the tree.
\end{proof}

Lastly, we remark that Merkle trees where the internal nodes have weights corresponding to the sum of the nodes below them are known as Merkle sum trees. They have been used extensively within the blockchain literature \cite{wilcox2014proving,dagher2015provisions,chalkias2020dapol}. The idea of tracing a path down the tree using a single random number dates back to \citet{wong1980efficient}.

\end{document}